\documentclass[a4paper,11pt]{article}
\usepackage{amsmath,amssymb,booktabs,graphicx}
\usepackage[hmargin=18mm,top=14mm,bottom=18mm]{geometry}
\usepackage{microtype}
\usepackage{xcolor}
\usepackage{slashed}
\usepackage{multicol}

\definecolor{rev}{RGB}{0,110,90}
\newif\ifrevdone
\newcommand{\reviewedend}{\normalcolor\global\revdonetrue}
\let\oldsection\section \renewcommand{\section}{\ifrevdone\normalcolor\fi\oldsection}
\let\oldsubsection\subsection \renewcommand{\subsection}{\ifrevdone\normalcolor\fi\oldsubsection}
\allowdisplaybreaks
\newcommand{\Gt}{\tilde\Gamma}\newcommand{\at}{\tilde\alpha}\newcommand{\kt}{\tilde k}
\newcommand{\Kb}{\bar K}\newcommand{\Dh}{\hat D}\newcommand{\Delh}{\hat\Delta}
\newcommand{\delh}{\hat\delta}\newcommand{\delbh}{\hat{\bar\delta}}
\newcommand{\cV}{\mathcal V}\newcommand{\cU}{\mathcal U}
\newcommand{\cT}{\mathcal T}
\title{Pair creation of neutral Dirac fermions by frame dragging\\in the ultracold Kerr--de Sitter geometry}
\author{Ryoma Mizutani and Nobuyuki Sawado\\[4pt]{\normalsize\itshape Department of Physics and Astronomy, Tokyo University of Science, Noda, Chiba 278-8510, Japan}}\date{}

\begin{document}

\maketitle
\vspace{-2em}
\begin{abstract}
{\normalcolor A uniform electric field creates particle--antiparticle pairs from the vacuum, the Schwinger effect. A rotating black hole also emits neutral fermions at zero Hawking temperature, although no electric field is present. The rotation enters the metric through an off-diagonal term, which describes the frame-dragging. Near the horizon of the ultracold Kerr--de Sitter black hole, the frame-dragging term is linear in the radial coordinate $r$, and the $t,r$ sector of the metric is proportional to $dt^2-dr^2$, as for a uniform electric field. We show that the frame-dragging can play the role of a uniform electric field. For a neutral fermion, we separate the Dirac equation on the near-horizon geometry and find that its radial part has the same form as Sauter's equation, with the azimuthal number as the charge and the angular eigenvalue as the mass. The transmission probability of each mode is then Sauter's exponential. To obtain the pair-creation probability directly, we change coordinates that co-rotate with the dragged space, where the Dirac equation becomes a Landau--Zener problem. We find the same exponential, of the form in Schwinger's formula. We derive the pair-creation rate as the weighted sum of this exponential over the azimuthal numbers and the angular eigenvalues. The rate is explicit apart from the angular eigenvalues, which we compute numerically. For a massless field the rate per unit four-volume is $1.0\times10^{-2}$, with the de Sitter radius $\ell_{\rm dS}=1$. The ultracold condition fixes the rotation parameter, so to change the rotation we add a charge, to which the fermion does not couple. Along the resulting ultracold Kerr--Newman--de Sitter family, we numerically find that in terms of the rotation the rate monotonically increases from zero. The pairs are therefore created by the rotation. Note that this rate is about the near-horizon region rather than the emission to infinity.}
\end{abstract}

\section{Introduction}
{\normalcolor In a uniform electric field, particle--antiparticle pairs are created from the vacuum, which is known as the Schwinger effect.} Sauter solved the Dirac equation in a uniform electric field in closed form and found that, to leading order in the weak-field limit, the transmission probability through the mass gap is an exponential \cite{Sauter31}. {\normalcolor The mass gap is the interval of energy between the positive-energy and the negative-energy states.} {\normalcolor The same exponential appears in the rate of vacuum decay that Schwinger obtained \cite{Schwinger51}.}

{\normalcolor The Schwinger effect also takes place near a charged black hole. Gibbons, and Damour and Ruffini, studied pair-creation by the electric field of a charged black hole \cite{Gibbons75,Damour75}.} {\normalcolor One such black hole is the ultracold Reissner--Nordstr\"om--de Sitter black hole, in which the three horizons merge and the Hawking temperature is zero \cite{Romans92}.} {\normalcolor In a near-horizon limit of this black hole the electric field is uniform \cite{Mann95,Belgiorno09}. For a charged fermion, the Dirac equation reduces to the one that Sauter solved, and the transmission probability and the imaginary part of the effective action are calculated exactly \cite{Belgiorno09} (see \cite{Belgiorno10} for the scalar case).}\reviewedend{}

Without any electric field, a rotating black hole also emits neutral fermions, even at zero Hawking temperature. Zel'dovich showed that a rotating body amplifies waves, and he proposed that it also emits spontaneously \cite{Zeldovich71,Zeldovich72}. Starobinsky then computed the amplification for a scalar field on the Kerr geometry \cite{Starobinsky73}. Later, Unruh and Page showed that a Kerr black hole emits massless fermions even when there is no thermal emission \cite{Unruh74,Page76}. The emission is in the modes with $0<\omega<m_q\Omega_H$, where $\omega$ is the frequency of the mode, the half-integer $m_q$ is its azimuthal number and $\Omega_H$ is the angular velocity of the horizon.

For the Kerr black hole, the rate of this emission has not been derived in closed form. The radial equation on the Kerr geometry is not 
Sauter's equation, and its mode functions are not written in the form of elementary or classical special functions. In the charged ultracold case, in contrast, the electric field near the horizon is uniform, and the equation reduces to Sauter's one. At a beginning, 
we look for a rotating geometry in which the rotation acts as a uniform electric field. Next, we derive the pair-creation rate on that geometry.

The frame-dragging near a horizon, dragging of space by a rotation, is written by a gauge field with the azimuthal number $m_q$ as the charge \cite{Iso06}. On the near-horizon geometry of the extremal Kerr black hole \cite{Bardeen99}, scalar and neutral Dirac fields reduce in this way to charged fields on AdS$_2$ with a constant electric field, and the separation constant acts as a mass \cite{Anninos19}.

To our best knowledge, on near-horizon geometries with frame-dragging, pair-creation without electric coupling has been studied only for scalars. Anninos and Anous computed the mean number of created particles for a neutral massless scalar on the rotating Nariai geometry, the near-horizon geometry of a Kerr--de Sitter black hole whose black-hole and cosmological horizons coincide \cite{AnninosAnous10}. Pair-creation of charged scalars has been computed on the near-extremal Kerr--Newman and rotating charged Nariai geometries, where the azimuthal number enters together with the charge of the field \cite{Chen17,ChenWei25}. These results include the case without electric coupling, with the charge of the field set to zero in the formulas of \cite{Chen17} or with the uncharged black hole discussed in \cite{ChenWei25}. For fermions, in contrast, the near-horizon computations of pair-creation that we know of are for charged fields on geometries without rotation \cite{Belgiorno09,Chen15,Chen26}. On a near-horizon geometry, pair-creation of a Dirac field by the frame-dragging has not been discussed yet. 

For the extremal Kerr case, the electric field by the frame-dragging becomes constant on AdS$_2$ \cite{Bardeen99,Anninos19}. 
On the near-horizon geometry of the ultracold Kerr--de Sitter black hole, we expect the frame-dragging has a role of a uniform electric field. 
When the $t,r$ sector of the near-horizon metric is $dt^2-dr^2$ instead of AdS$_2$, this field should be uniform, as in the problem that Sauter solved.

In the ultracold Kerr--de Sitter black hole, as in the charged ultracold case, the three horizons merge and the Hawking temperature is zero. Its near-horizon metric is \cite{Anninos10,Booth99,Mariani26}
\begin{equation}\label{eq:metric}
ds^2=\Gt(\theta)\,(dt^2-dr^2)-\Gt\at\,d\theta^2-\gamma\,(d\varphi+\kt r\,dt)^2 ,
\end{equation}
\begin{equation}\label{eq:funcs}
\Gt=\frac{\rho_c^2\,r_c}{a^2+r_c^2},\quad
\at=\frac{a^2+r_c^2}{r_c\,\Delta_\theta},\quad
\gamma=\frac{\Delta_\theta\,(r_c^2+a^2)^2\sin^2\theta}{\rho_c^2\,\Xi^2},\quad
\kt=-\frac{2a\,r_c^2\,\Xi}{(a^2+r_c^2)^2},
\end{equation}
where $a$ is the rotation parameter and $r_c$ is the radius of the merged horizon (Section 2.1). In this metric the $t,r$ sector is $dt^2-dr^2$ times a function of $\theta$, and $r$ appears only in the combination $d\varphi+\kt r\,dt$, with constant $\kt$. The term $\kt r\,dt$ is off-diagonal and describes the frame-dragging. It is linear in $r$, like the potential of a uniform electric field.

In this paper, we show that the frame-dragging alone can play the role of a uniform electric field in the Schwinger-like effect. For a neutral fermion, we separate the Dirac equation on the near-horizon geometry and find that its radial part has the same form as the equation that Sauter solved for a uniform electric field. By comparison with the Schwinger effect, the azimuthal number is identified as the charge, and the separation constant of the angular equations, which we call the angular eigenvalue, acts as the mass. The transmission probability of each mode is then Sauter's exponential (Sections 2 and 3).

The pair-creation is defined in terms of a transition between an in-vacuum and an out-vacuum, which are vacua with no particles at early times and at late times. Since the metrics of \eqref{eq:metric} is time-independent, the vacua are defined from the scattering of the modes and the transmission probability is then identified with the mean number of created pairs \cite{Belgiorno09}. We obtain the same number directly in the coordinates that co-rotate with the dragged space. In this case, the metrics now depend on time and each mode has the special limit on an early 
and a late time. 
In these coordinates, we show that the off-diagonal term becomes a time-dependent gauge field and the problem reduces to a Landau--Zener formula
for the Dirac equation, which is a two-level system with a linear crossing in time. We then obtain the pair-creation probability of each mode from the Landau--Zener formula, and we find the same exponential as the transmission probability, of the form in Schwinger's formula (Section 4).

We derive the pair-creation rate as the weighted sum of this exponential over the azimuthal numbers and the angular eigenvalues. Each term of this sum is an elementary function of $\kt$, $m_q$ and the angular eigenvalue, so the rate can be exactly obtained but the angular eigenvalues are compute numerically. For a massless field, the rate per unit four-volume is $1.0\times10^{-2}$, with the de Sitter radius $\ell_{\rm dS}=1$ (Section 4).

We also find that, for a massless field the rate increases as the rotation parameter $a$ grows along the ultracold Kerr--Newman--de Sitter family. The ultracold Kerr--de Sitter black hole has a single value of $a$, so to change the rotation we add a charge and obtain this family. A neutral field does not couple to the charge, so the same equations hold along the family. Numerically it goes monotonically from zero at the non-rotating $a=0$ to its largest value at the Kerr--de Sitter end (Section 5).

Together, these results describe a Schwinger effect caused by rotation for a neutral fermion, in a geometry where the frame-dragging gives a uniform field. They are the rotating counterpart of the charged ultracold case \cite{Belgiorno09,Belgiorno10}.

The pair-creation formulation of the present paper, however, is valid only at the vicinity of the horizon. 
We are not able to compare to the emission by Unruh and Page. Section 6 states what is required for the discussion.

\section{Dirac field on the near-horizon ultracold Kerr--de Sitter geometry}
We separate the Dirac equation on the near-horizon geometry into a radial part and an angular part. 
We employ the method in which Chandrasekhar succeeded to in separating the Dirac equation on the Kerr geometry~\cite{Chandra76}. 

\subsection{Geometry}
Near the horizon of the ultracold Kerr--de Sitter black hole, the angular velocity of the frame-dragging has a constant gradient. The rotation appears in this near-horizon geometry as the term $\kt r\,dt$, with constant $\kt$. We use the signature $(+,-,-,-)$, set $\hbar=c=G=1$ and set the de Sitter radius to one, $\ell_{\rm dS}=1$, so that the cosmological constant is $3/\ell_{\rm dS}^2=3$. The metric is defined by \eqref{eq:metric} and \eqref{eq:funcs} \cite{Anninos10,Booth99}, where $a$ is the rotation parameter, $r_c$ is the horizon radius, $\Delta_\theta=1+a^2\cos^2\theta$, $\rho_c^2=r_c^2+a^2\cos^2\theta$ and $\Xi=1+a^2$. Here $t$ is the time and $r$ is the radial coordinate, both on the whole real line, $0\le\theta\le\pi$, and the azimuthal angle $\varphi$ with period $2\pi$. For the ultracold limit, first we take the limit for merging the inner and the outer horizons, and next the merged horizon approaches to the cosmological horizon.  
Eventually, the three horizons merge and the parameters $a$, $r_c$ and $\kt$ are fixed as
\begin{equation}\label{eq:params}
a^2=7-4\sqrt3,\qquad r_c^2=\frac{2}{\sqrt3}-1,\qquad \kt=-\sqrt3 .
\end{equation}
With this metric, space is dragged in the $\varphi$ direction with the angular velocity
\begin{equation}
\Omega=-\frac{g_{t\varphi}}{g_{\varphi\varphi}}=-\kt r .
\end{equation}
Its gradient is therefore the constant $-\kt$, which will play role as a uniform electric field in Section 3 and 4.

Note that the limit geometry \eqref{eq:metric} itself contains no horizon, 
which is a result of the limits by Booth and Mann \cite{Booth99}, and then the $t,r$ sector is $dt^2-dr^2$ on the whole plane. 
Therefore, "near-horizon" means the region around the merged horizon of the full solution.

\subsection{Dirac equation}
We find on this geometry that the Dirac equation has a unique combination of the spin coefficients, $q$, 
which appears together with its complex conjugate. To show this, we employ the null tetrad
\begin{equation}\label{eq:tetrad}
l^\mu=\frac{(1,\,1,\,0,\,-\kt r)}{\sqrt{2\Gt}},\qquad
n^\mu=\frac{(1,\,-1,\,0,\,-\kt r)}{\sqrt{2\Gt}},\qquad
m^\mu=\frac{1}{\sqrt2}\Bigl(0,\,0,\,\frac{1}{\sqrt{\Gt\at}},\,\frac{i}{\sqrt{\gamma}}\Bigr)
\end{equation}
in the coordinates $(t,r,\theta,\varphi)$ and use the Newman--Penrose formalism in the conventions of Chandrasekhar \cite{Chandra76}. 
We denote the spin coefficients with the subscript NP. Since the spin coefficients $\epsilon_{\rm NP}$, $\rho_{\rm NP}$, $\mu_{\rm NP}$ and $\gamma_{\rm NP}$ vanish in this tetrad, they do not appear in the Dirac equation. The remaining coefficients enter only through $q\equiv\pi_{\rm NP}-\alpha_{\rm NP}=\beta_{\rm NP}-\tau_{\rm NP}$, whose explicit form is given in Section 2.3. We write $D=l^\mu\partial_\mu$, $\Delta=n^\mu\partial_\mu$, $\delta=m^\mu\partial_\mu$ and $\bar\delta=\bar m^\mu\partial_\mu$. 
In terms of these definitions, the Dirac equation with the mass $\mu$\footnote{please do not the spin coefficient $\mu_{\rm NP}$} 
is written as
\begin{equation}\label{eq:npdirac}
\begin{aligned}
DF_1+(\bar\delta+q)F_2&=\tfrac{i\mu}{\sqrt2}\,G_1, &
\Delta F_2+(\delta+q)F_1&=\tfrac{i\mu}{\sqrt2}\,G_2,\\
DG_2-(\delta+\bar q)G_1&=\tfrac{i\mu}{\sqrt2}\,F_2, &
\Delta G_1-(\bar\delta+\bar q)G_2&=\tfrac{i\mu}{\sqrt2}\,F_1 ,
\end{aligned}
\end{equation}
where $(F_1,F_2,G_1,G_2)$ are the components of the Dirac spinor in the spinor basis of the tetrad \eqref{eq:tetrad}. In \eqref{eq:npdirac} the geometry enters only through the four derivatives and $q$, which is what allows the separation in the next subsection.

\subsection{Separation of the Dirac equation}
The Dirac equation separates into two radial equations and four angular equations, with a common separation constant $\lambda$. 
We define a mode $m_q\in\mathbb Z+\frac12$ of $e^{-i\omega t+im_q\varphi}$, and multiply each equation of \eqref{eq:npdirac} by 
$\sqrt{2\Gt}$. We denote the rescaled operators with a hat, for example $\Dh=\sqrt{2\Gt}\,D$. On this mode they become
\begin{equation}\label{eq:defs}
\Dh=\partial_r-i\Kb,\quad \Delh=-\partial_r-i\Kb,\quad
\delh=\mathcal D-M_c,\quad \delbh=\mathcal D+M_c,\quad
\sqrt{2\Gt}\,q=\cV+i\cU ,\qquad
\Kb(r)=\omega+\kt m_q r,
\end{equation}
\begin{equation}\label{eq:angops}
\mathcal D=\frac{1}{\sqrt{\at}}\frac{d}{d\theta},\quad
M_c=m_q\sqrt{\frac{\Gt}{\gamma}},\quad
\cV=\frac{\bigl[\ln(\Gt^2\gamma)\bigr]'}{4\sqrt{\at}},\quad
\cU=\frac{\kt}{4}\sqrt{\frac{\gamma}{\Gt}},
\end{equation}
where the prime is $d/d\theta$. The mass terms become $i\bar MG_j$ and $i\bar MF_j$ with $j=1,2$, where $\bar M(\theta)=\mu\sqrt{\Gt}$. After the rescaling, the coordinate $r$ enters only through $\Kb$, which is linear in $r$, and the mass enters only through $\bar M(\theta)$. We therefore write
\begin{equation}\label{eq:ansatz}
(F_1,F_2,G_1,G_2)=e^{-i\omega t+im_q\varphi}\bigl(e^{i\Lambda}R_+S_1,\ e^{i\Lambda}R_-S_2,\ e^{-i\Lambda}R_-S_3,\ e^{-i\Lambda}R_+S_4\bigr).
\end{equation}
Here $R_\pm=R_\pm(r)$ and $S_i=S_i(\theta)$ with $i=1,\dots,4$. The function $\Lambda(\theta)$ is a real phase, which we choose in Section 2.4 to remove $\cU$. For the radial functions we require
\begin{equation}\label{eq:radialsys}
\Dh R_+=\lambda R_-,\qquad \Delh R_-=-\lambda R_+ .
\end{equation}
Then \eqref{eq:npdirac} becomes the radial pair equations \eqref{eq:radialsys} and the angular equations
\begin{equation}\label{eq:angular}
\begin{aligned}
\mathcal DS_2+\bigl[\cV+i(\cU+\Lambda'/\sqrt{\at})+M_c\bigr]S_2+\lambda S_1&=i\bar M\,e^{-2i\Lambda}S_3,\\
\mathcal DS_1+\bigl[\cV+i(\cU+\Lambda'/\sqrt{\at})-M_c\bigr]S_1-\lambda S_2&=i\bar M\,e^{-2i\Lambda}S_4,\\
\mathcal DS_3+\bigl[\cV-i(\cU+\Lambda'/\sqrt{\at})-M_c\bigr]S_3-\lambda S_4&=-i\bar M\,e^{+2i\Lambda}S_2,\\
\mathcal DS_4+\bigl[\cV-i(\cU+\Lambda'/\sqrt{\at})+M_c\bigr]S_4+\lambda S_3&=-i\bar M\,e^{+2i\Lambda}S_1 .
\end{aligned}
\end{equation}
The values of $\lambda$ are fixed by the angular equations \eqref{eq:angular}, 
and $\lambda$ plays the role of mass in the radial pair equations \eqref{eq:radialsys}. 
We discuss values of $\lambda$ in the next subsection.

\subsection{Angular eigenvalues}
For a massless field the separation constant $\lambda$ takes discrete real values. We call these values as the angular eigenvalues. 
Since the pairs $(S_1,S_2)$ and $(S_3,S_4)$ decouple for $\mu=0$ and have the same spectrum, it is enough to solve the two 
equations for $(S_1,S_2)$. For simplicity, we take $\Lambda'=-\sqrt{\at}\,\cU$, and $S_i=(\Gt^2\gamma)^{-1/4}u_i$, $i=1,2$. We 
employ the coordinate $x:=\int_0^\theta\sqrt{\at}\,d\theta'$ along the meridian, where $x\in [0,~L=2.3429]$. 
The first pair then becomes
\begin{equation}\label{eq:usys}
\frac{du_1}{dx}-M_cu_1=\lambda u_2,\qquad
\frac{du_2}{dx}+M_cu_2=-\lambda u_1 .
\end{equation}
$M_c$ diverges at the north pole $\theta=0$ and also the south pole $\theta=\pi$, 
and then, only one of the two local solutions can be normalizable. 
Therefore, the spectrum of the normalizable solution on the whole space should be discrete. 
It is also real, because $\lambda^2$ is the eigenvalue of a self-adjoint problem and is non-negative, as we show in Section 4.3. The eigenvalues come in pairs $\pm\lambda$. The two members of a pair are the same solution, because the change $\lambda\to-\lambda$, $R_-\to-R_-$, $(S_2,S_3)\to-(S_2,S_3)$ leaves \eqref{eq:radialsys}, \eqref{eq:angular} and the spinor \eqref{eq:ansatz} unchanged for every $\mu$. 
Without loss of generality, we impose $\lambda>0$. Since the situation is similar for $m_q$ and $-m_q$, 
we label the eigenvalues $\lambda_n$ by $|m_q|$ and by $n$, the number of nodes of $u_1$.

The equations \eqref{eq:usys} has no closed form, for finding the eigenvalues, we have to rely on the numerical analysis. 
Eliminating $u_2$ from the equations, we obtain a second-order equation.  We solve it by the shooting method from both poles.

We summarize our numerical result of the eigenvalues in Table~\ref{tab:lambda}.  
We find that the eigenvalues almost linearly grow in the number of nodes $n$ and in $|m_q|$. 
At $|m_q|=\frac12$ the steps in $n$ are $1.42$ and $1.36$, and at $n=0$ the steps in $|m_q|$ are $1.02$ and $0.99$.

At large $|m_q|$, the eigenvalues approach the levels of a harmonic oscillator. 
To see this, we expand $M_c^2$ about its minimum at the equator, so that the second-order equation for $u_1$ becomes the equation of a harmonic oscillator. From the energy levels of this oscillator,  we directly obtain
\begin{equation}\label{eq:asym}
\lambda_n\simeq w_0|m_q|+\Bigl(n+\frac12\Bigr)\sqrt{\frac{f_2}{w_0}},\qquad w_0=0.9647,\qquad f_2=3.1098 .
\end{equation}
Here $w_0$ is the minimum of $M_c/m_q$, which is at the equator, and $f_2$ is the second derivative of $M_c/m_q$ in $x$ at the equator. 
In Section 4.4, we will use \eqref{eq:asym} for the derivation of the pair-creation rate. 

For $\mu\neq0$, the pairs $(S_1,S_2)$ and $(S_3,S_4)$ tend to couple with each other, and then, degeneracy of the $n=0$ eigenvalue 
is lifted and the eigenvalues are of the four-component system \eqref{eq:angular}. They are real because $\lambda^2$ is real and non-negative for every $\mu$ (Section 4.3). We compute the $n=0$ eigenvalues for $\mu=0.1$ with $|m_q|\le\frac72$ and also for $\mu=0.3$ with $|m_q|=\frac12$. 
At $\mu=0.1$, the lowest degenerate eigenvalue $1.2179$ of Table~\ref{tab:lambda} ($|m_q|=\frac12$, $n=0$) splits into $1.2067$ and $1.2315$.

We denote the two eigenvalues such as $\lambda_{n+}$ is the larger eigenvalue and $\lambda_{n-}$ is the smaller eigenvalue. 
For $\mu=0$ the two eigenvalues coincide $\lambda_{n+}=\lambda_{n-}=\lambda_n$. We sometimes employ the simplified expression as $\lambda_n$ 
or $\lambda$ when the label is not essential. 
Sometimes, we use the expression like $\lambda_{n\pm}(m_q)$ when we explicitly want to show the dependence on $m_q$, and also 
$\lambda_0(\frac12)$ for the lowest eigenvalue at $|m_q|=\frac12$.

\begin{table}[htbp]
\centering
\caption{Angular eigenvalues $\lambda_n$ for $\mu=0$ on the near-horizon ultracold Kerr--de Sitter geometry.}
\label{tab:lambda}
\begin{tabular}{cccc}
\toprule
$|m_q|$ & $n=0$ & $n=1$ & $n=2$\\
\midrule
$1/2$ & 1.217943 & 2.635555 & 3.992988\\
$3/2$ & 2.239871 & 3.750165 & 5.163533\\
$5/2$ & 3.231418 & 4.796686 & 6.258831\\
\bottomrule
\end{tabular}
\end{table}

\section{Transmission probability}
Eliminating $R_-$ from \eqref{eq:radialsys} and using $\Kb'=\kt m_q$, where the prime is now $d/dr$, we obtain
\begin{equation}\label{eq:radial}
R_+''+\bigl[(\omega+\kt m_qr)^2-i\kt m_q-\lambda^2\bigr]R_+=0 .
\end{equation}
We find that \eqref{eq:radial} has exactly the same structure as Sauter solved for a uniform electric field. 
For the function $R_-$, it is the solution of the same equation but $-i\kt m_q$ is replaced by $+i\kt m_q$. 
This is the Weber equation, whose solutions are parabolic cylinder functions. 
By comparison, we present original Sauter's equation. He considered a Dirac particle of charge $e$, mass $m$, energy $p_0$ and transverse momentum $p_\perp$ in a uniform electric field $E$ along $X$. He wrote the Dirac equation as a pair of first-order equations for two functions \cite{Sauter31}. Eliminating one of them gives, for either function $y(X)$,
\begin{equation}
y''+\bigl[(p_0-eEX)^2\mp ieE-m^2-p_\perp^2\bigr]y=0 .
\end{equation}
Here the prime means $d/dX$, and the two signs belong to the two functions. 
Comparing this equation with \eqref{eq:radial}, we find the correspondence
\begin{equation}\label{eq:dict}
eE\ \leftrightarrow\ -\kt m_q,\qquad m^2+p_\perp^2\ \leftrightarrow\ \lambda_n^2 .
\end{equation}
That is, the azimuthal number acts as the charge and the constant $-\kt$ of the frame-dragging as the electric field. The angular eigenvalue plays the role of the mass, or more exactly $\lambda_n^2$ corresponds to $m^2+p_\perp^2$, the mass and the transverse momentum together. With this correspondence, Sauter's results can be applied to our radial equations.

In the following, the transmission probability through the mass gap is called Sauter's exponential. 
Along $r$, the mass gap is the interval where $(\omega+\kt m_qr)^2<\lambda^2$. Sauter obtained this probability, which we write $|\cT|^2$, to leading order in the weak-field limit \cite{Sauter31}. But for the Weber equation, the same exponential is exact \cite{Nikishov69,Belgiorno09},
\begin{equation}\label{eq:T}
|\cT|^2=\exp\Bigl(-\frac{\pi\lambda^2}{|\kt m_q|}\Bigr).
\end{equation}
The frequency $\omega$ only shifts the mass gap along $r$, so it does not appear in \eqref{eq:T}. For a massless field the transmission probability is largest for $|m_q|=\frac12$ and $n=0$, where $\lambda_0=1.2179$ (Table~\ref{tab:lambda}) gives $|\cT|^2=4.6\times10^{-3}$.

To identify the transmission probability as a pair-creation probability, we need the in- and out-vacua. In the coordinates of Section 2, where a mode changes in time only by the phase $e^{-i\omega t}$, the vacua are defined from the scattering of the modes, and the transmission probability is then identified with the mean number of created pairs \cite{Belgiorno09}. Following this identification, we take the transmission probability $|\cT|^2$ of a mode to be the mean number of pairs created in that mode. In Section 4, we use coordinates in which each mode has an early and a late form, so that the in- and out-vacua are defined directly, and we obtain the same number.

\section{Pair-creation}
We can now demonstrate that the pair-creation probability of each mode is the same exponential as the transmission probability in the co-rotating coordinates where the metric depends on time. In Section 4.1, we write the off-diagonal term of the metric as a gauge field and move to its time-dependent gauge. We rewrite the Dirac equation in this gauge to a two-level system in Section 4.2. In the final two sections, 4.3 and 4.4, we define the vacua and obtain the probability and sum over the modes.

\subsection{Frame-dragging as a gauge field}
In fact, the off-diagonal term of the metric acts as a gauge field, with the azimuthal number as the charge \cite{Iso06}. In Section 3, we identified the charge and the field strength from the radial equation. Here we find them in the metric. We rewrite the off-diagonal term of the metric \eqref{eq:metric} as $A$,
\begin{equation}\label{eq:Adef}
ds^2=\Gt\,(dt^2-dr^2)-\Gt\at\,d\theta^2-\gamma\,(d\varphi+A)^2,\qquad A=A_\mu dx^\mu=\kt r\,dt,\qquad A_\mu=\frac{g_{\mu\varphi}}{g_{\varphi\varphi}}\quad(\mu=t,r,\theta) .
\end{equation}
When we write the metric in terms of $A$, the Dirac action takes the form that of a gauged model. The action of the Dirac field $\psi$ is written as $S=\int d^4x\,\sqrt{-g}\;\bar\psi\,(i\slashed\nabla-\mu)\,\psi$. Let $\hat e_a{}^\mu$ be the frame of the three directions $t$, $r$ and $\theta$, dual to $(\sqrt{\Gt}\,dt,\ \sqrt{\Gt}\,dr,\ \sqrt{\Gt\at}\,d\theta)$. On a mode $e^{im_q\varphi}$, the Dirac operator is
\begin{equation}\label{eq:action}
\slashed\nabla=\gamma^a\hat e_a{}^{\mu}\,(\partial_\mu-im_qA_\mu)+\frac{\sqrt{\gamma}}{4\Gt}\,F_{rt}\,\gamma^0\gamma^1\gamma^3+(\text{terms without }A) .
\end{equation}
Here $\gamma^a$ with an index are the Dirac matrices, and $\gamma$ without an index is the function in the metric. The first term has the form of the Dirac operator in QED, $\gamma^\mu(\partial_\mu-ieA_\mu)$, with the charge $e$ replaced by the azimuthal number $m_q$. In the second term, $A$ enters through the field strength $F_{rt}=\partial_rA_t-\partial_tA_r$. The terms without $A$ are $\gamma^2\,\partial_\theta\ln(\Gt^2\gamma)/(4\sqrt{\Gt\at})$ and also $im_q\gamma^3/\sqrt{\gamma}$.

A shift of the angle $\varphi$ is the gauge transformation of this gauge field, i.e., 
the shift $\varphi\to\varphi+\chi(t,r)$ changes $A$ to $A-d\chi$ and multiplies the mode 
by a phase that depends on $t$ and $r$, and the action is invariant under this transformation. 
Unlike $A$, the field strength $F_{rt}=\kt$ is constant and does not depend on the gauge choice.

For a uniform electric field, the gauge choice select whether the problem is static or depends on time. 
The static gauge $A_t=-EX$ defines the transmission probability \cite{Sauter31,Belgiorno09}, whereas the time-dependent gauge $A_X=Et$ 
defines the pair-creation probability of each mode \cite{Nikishov69}. Both are defined by the same exponential. 
Since the gauge field $A=\kt r\,dt$ of \eqref{eq:Adef} is in the static gauge, the result in Section 3 gives a transmission probability. 
In this section, we study the case of the time-dependent gauge.

The co-rotating coordinates put $A$ in its time-dependent gauge. The change of coordinates is
\begin{equation}\label{eq:phiprime}
\varphi_{\rm co}=\varphi+\kt rt,\qquad d\varphi+\kt r\,dt=d\varphi_{\rm co}-\kt t\,dr .
\end{equation}
This is the gauge transformation with $\chi=\kt rt$, and it gives $A_r=-\kt t$. The metric becomes
\begin{equation}\label{eq:metric-t}
ds^2=\Gt(\theta)\,(dt^2-dr^2)-\Gt\at\,d\theta^2-\gamma\,(d\varphi_{\rm co}-\kt t\,dr)^2 .
\end{equation}
In these coordinates the components of the metric depend on $t$ but not on $r$, so $\partial_r$ is a Killing vector. Since $\Omega=-\kt r$, the new angle is $\varphi_{\rm co}=\varphi-\Omega t$, the angle measured from the dragged space. We therefore call $(t,r,\theta,\varphi_{\rm co})$ the co-rotating coordinates. We call $(t,r,\theta,\varphi)$, in which the metric does not depend on $t$, the time-independent coordinates.

\subsection{Dirac equation in the time-dependent gauge}
In the time-dependent gauge we reduce the Dirac equation for each mode to a two-level system with a linear crossing in time. We keep the tetrad vectors \eqref{eq:tetrad}, and in the co-rotating coordinates the $\varphi_{\rm co}$ components of $l^\mu$ and $n^\mu$ become $\pm\kt t/\sqrt{2\Gt}$. We again call a solution of the form $e^{ikr+im_q\varphi_{\rm co}}$, with momentum $k$ along $r$, a mode. On this mode the operators \eqref{eq:defs} become
\begin{equation}
\Dh=\partial_t+i\tilde K,\qquad \Delh=\partial_t-i\tilde K,\qquad \tilde K(t)=k+\kt m_qt ,
\end{equation}
and $\delh$, $\delbh$ are unchanged. In the ansatz \eqref{eq:ansatz} we replace $e^{-i\omega t+im_q\varphi}$ by $e^{ikr+im_q\varphi_{\rm co}}/2\pi$ and $R_\pm(r)$ by $T_\pm(t)$. The angular equations \eqref{eq:angular} do not change, and $\lambda_n$ and $\Lambda$ are the same. The time part then obeys
\begin{equation}\label{eq:LZ}
i\dot T=HT,\qquad H=\tilde K\sigma_3-\lambda\sigma_2,\qquad T=\begin{pmatrix}T_+\\T_-\end{pmatrix}.
\end{equation}
Each component of $T$ again satisfies the Weber equation, as in a uniform electric field in the time-dependent gauge \cite{Nikishov69}. The matrix $H$ has two levels $\pm\epsilon(t)$ with $\epsilon=\sqrt{\tilde K^2+\lambda^2}$, which are closest at the time $t_c=-k/(\kt m_q)$. We call $t_c$ the crossing time. To define the vacua we first need the inner product of these modes.

\subsection{In- and out-vacua and the pair-creation probability}
The inner product of two modes of Section 4.2 reduces to the product $T_1^\dagger T_2$ of their time parts. We label a mode by $\ell=(k,m_q,n,\eta)$. On a slice of constant $t$ the inner product of two spinors $\Psi=(F_1,F_2,G_1,G_2)$ and the normalization of the angular functions are
\begin{equation}\label{eq:ip}
(\Psi_1,\Psi_2)=\int\Psi_1^\dagger\Psi_2\,\varrho\,dr\,d\theta\,d\varphi_{\rm co},\quad \varrho=\Gt\sqrt{\at\gamma},\qquad
\int_0^\pi\!(|S_1|^2+|S_4|^2)\varrho\,d\theta=\int_0^\pi\!(|S_2|^2+|S_3|^2)\varrho\,d\theta=1 .
\end{equation}
The angular equations \eqref{eq:angular} relate the pair $(S_1,S_4)$ to the pair $(S_2,S_3)$ by an operator and its adjoint with respect to the weight $\varrho$, so each pair obeys a self-adjoint eigenvalue problem for $\lambda^2$, and $\lambda^2$ is real and non-negative for every $\mu$. Angular functions with different $\lambda^2$ are therefore orthogonal in each of the two angular integrals of \eqref{eq:ip}. When two eigenvalues are equal, as $\lambda_{n+}=\lambda_{n-}$ for $\mu=0$, we choose their angular functions to be orthogonal. So the inner product of two modes $\ell_1$ and $\ell_2$ is $\delta_{\ell_1\ell_2}T_1^\dagger T_2$, where $T_1$ and $T_2$ are the time parts of the two modes and the delta in $k$ is a delta function. {\normalcolor This inner product is conserved, because $H$ in \eqref{eq:LZ} is Hermitian.} With normalized angular functions and $T^\dagger T=1$, the modes are orthonormal. It is therefore enough to follow the time part $T$ when we relate the in and out modes.

The adiabatic limits at $t\to\mp\infty$ define the in and out solutions of \eqref{eq:LZ}. These limits exist because the eigenvectors of $H$ become constant at early and late times. Let $e_\pm(t)$ be the eigenvectors of $H$ at time $t$, with eigenvalues $\pm\epsilon$. In this basis we expand
\begin{equation}
T=\alpha(t)\,e^{-i\Phi}e_++\beta(t)\,e^{i\Phi}e_-,\qquad \Phi=\int_0^t\epsilon\,dt' .
\end{equation}
The eigenvectors $e_\pm$ depend on $t$ only through the mixing angle $\Theta$, which is defined by $\tan\Theta=\lambda/\tilde K$. This angle changes by $\pi$ in total, and its time derivative $\dot\Theta$ falls as $1/t^2$, while the level spacing $2\epsilon$ grows as $|t|$. The ratio of $|\dot\Theta|$ to $2\epsilon$ therefore falls as $1/|t|^3$, so $\alpha$ and $\beta$ have limits at $t\to\pm\infty$ and the in and out solutions are well defined. The in solution $U^{\rm in}$ has $(\alpha,\beta)\to(1,0)$ at $t\to-\infty$, and the in solution $V^{\rm in}$ has $(\alpha,\beta)\to(0,1)$ at $t\to-\infty$. The out solutions $U^{\rm out}$, $V^{\rm out}$ are defined in the same way at $t\to+\infty$. Equation \eqref{eq:LZ} has only two independent solutions, so each in solution is a combination of the two out solutions.

The pair-creation probability of a mode is the mean number of out particles that the in-vacuum contains in that mode. Let $u^{\rm in}_\ell$ and $v^{\rm in}_\ell$ be the modes of Section 4.2 with $T=U^{\rm in}$ and $T=V^{\rm in}$, and let $\bar\ell$ be $\ell$ with the signs of $k$ and $m_q$ reversed. We expand the field operator in these modes and define the in-vacuum,
\begin{equation}
\hat\Psi=\sum_\ell\bigl[\hat a^{\rm in}_\ell u^{\rm in}_\ell+\hat b^{{\rm in}\dagger}_{\bar\ell}v^{\rm in}_\ell\bigr],\qquad
\hat a^{\rm in}_\ell|0_{\rm in}\rangle=\hat b^{\rm in}_{\bar\ell}|0_{\rm in}\rangle=0 .
\end{equation}
Here $\hat a^{\rm in}_\ell$ and $\hat b^{\rm in}_\ell$ annihilate an in particle and an in antiparticle, and the out-vacuum is defined in the same way. The limits $\alpha_\ell=\alpha(+\infty)$ and $\beta_\ell=\beta(+\infty)$ of the in solution $U^{\rm in}$ are the Bogoliubov coefficients,
\begin{equation}\label{eq:bog}
U^{\rm in}=\alpha_\ell\,U^{\rm out}+\beta_\ell\,V^{\rm out},\qquad |\alpha_\ell|^2+|\beta_\ell|^2=1 .
\end{equation}
With \eqref{eq:bog}, the in-vacuum contains on average $|\beta_\ell|^2$ out particles in the mode $\ell$.

The Landau--Zener formula~\cite{Zener32} shows that $|\beta_\ell|^2$ is the same exponential as the transmission probability. We shift the time to $t'=t-t_c$ and rotate about $\sigma_3$ so that $\sigma_2$ becomes $\sigma_1$. Equation \eqref{eq:LZ} is then the Landau--Zener problem, and the formula gives
\begin{equation}\label{eq:beta}
|\beta_\ell|^2=\exp\biggl(-\frac{\pi\lambda_{n\eta}^2}{|\kt m_q|}\biggr).
\end{equation}
The formula is exact for \eqref{eq:LZ}, because $\tilde K$ is linear in $t$ and $\lambda$ is constant. The result is the exponential \eqref{eq:T} of Section 3 with the same $m_q$ and $\lambda$. The momentum $k$ only shifts the crossing time, so the probability does not depend on $k$. Every $k$ therefore contributes equally to the rate of Section 4.4.

\subsection{Pair-creation rate}
We derive the pair-creation rate as the weighted sum of $|\beta_\ell|^2$ over the azimuthal numbers and the angular eigenvalues. The weight $|\kt m_q|/2\pi$ is the number of values of $k$ whose crossing time lies in a unit interval of $t$, counted per unit length in $r$. To count these values, we put the Dirac field in a box of length $L_r$ in $r$ with periodic boundary conditions, so that $k$ is a multiple of $2\pi/L_r$. We count the modes whose crossing time lies in $|t|\le\tau$, that is, the modes with $|k|\le|\kt m_q|\tau$. For each $(m_q,n,\eta)$ the number of these values of $k$ is $|\kt m_q|\tau L_r/\pi$. Each of these modes contributes $|\beta_\ell|^2$ to $\langle N_{\rm pair}\rangle$, the mean number of pairs created in the box during $|t|\le\tau$. The rate per unit coordinate $t$ and $r$ is therefore
\begin{equation}\label{eq:Gamma}
\Gamma=\lim_{\tau,L_r\to\infty}\frac{\langle N_{\rm pair}\rangle}{2\tau L_r}
=\sum_{m_q\in\mathbb Z+\frac12}\ \sum_{n\ge0}\ \sum_{\eta=\pm}\frac{|\kt m_q|}{2\pi}\,
\exp\Bigl(-\frac{\pi\lambda_{n\eta}(m_q)^2}{|\kt m_q|}\Bigr).
\end{equation}
This is the counting of Nikishov for a uniform electric field, in which the momentum along the field fixes the time at which a pair is created \cite{Nikishov69}.

For a massless field we argue that the sum \eqref{eq:Gamma} converges. By \eqref{eq:asym} the exponent $-\pi\lambda^2/|\kt m_q|$ decreases linearly in $|m_q|$ at large $|m_q|$, so the terms fall exponentially in $|m_q|$ at fixed $n$. At fixed $m_q$ and large $n$ the eigenvalue $\lambda_n$ is much larger than $M_c$ away from the poles, so in that region \eqref{eq:usys} has solutions that oscillate in $x$ with wavenumber $\lambda$. The region near each pole adds only a phase that does not depend on $n$, because near the pole $M_c$ is $m_q$ divided by the distance in $x$ to the pole. The eigenvalues therefore grow linearly in $n$ with the step $\pi/L=1.34$, where $x$ runs from $0$ to $L$, and the computed steps $1.42$ and $1.36$ at $|m_q|=\frac12$ are already close to this value (Table~\ref{tab:lambda}). So the terms fall at least exponentially in $n$ at fixed $m_q$ as well. For $\mu\neq0$ we do not examine the convergence.

Our main result is \eqref{eq:Gamma} for a massless field. Each term of the sum is an elementary function of $\kt$, $m_q$ and $\lambda_{n\eta}$, so the rate is explicitly calculated except for the eigenvalues, which we rely on the numerical analysis. Each term contains an exponential of the form in Schwinger's formula, but the rate contains neither an electric field nor a charge of the Dirac field. For $\mu\neq0$ the same derivation gives \eqref{eq:Gamma} with the eigenvalues $\lambda_{n\eta}$, but we computed only the $n=0$ eigenvalues of Section 2.4, and we do not evaluate the rate.

The rate \eqref{eq:Gamma} is the mean number of pairs created per unit $t$ and $r$, not the decay rate of the vacuum that Schwinger computed \cite{Schwinger51}. In the decay rate, $-\ln(1-|\beta_\ell|^2)$ takes the place of $|\beta_\ell|^2$ \cite{Nikishov69}, although the two contain the same exponential.

For a massless field we obtain a rate per unit four-volume of $1.0\times10^{-2}$, with the de Sitter radius $\ell_{\rm dS}=1$. This is $\Gamma$ divided by $V_2$, the proper four-volume per unit $t$ and $r$, so it is an average over the angles. For $\mu=0$ the two values $\lambda_{n\pm}$ are equal, so the sum over $\eta$ gives a factor 2. We use the eigenvalues computed up to $|m_q|=\frac92$ (Table~\ref{tab:lambda} lists those up to $|m_q|=\frac52$) and the asymptotic form \eqref{eq:asym} for larger $|m_q|$. We obtain
\begin{equation}
\Gamma=8.3\times10^{-3},\qquad \frac{\Gamma}{V_2}=1.01\times10^{-2},\qquad V_2=2\pi\int_0^\pi\Gt^{3/2}\sqrt{\at\gamma}\,d\theta=0.824 .
\end{equation}
At the precision given here, all of $\Gamma$ comes from $n=0$. Because of the weight $|\kt m_q|$, the terms of the sum are largest at $|m_q|=\frac32$.

The values of $\kt$ and $\lambda$ depend on the scale of $t$ and $r$, but the exponent and $\Gamma/V_2$ do not. The form \eqref{eq:metric} allows a common constant rescaling of $t$ and $r$, which multiplies $\Gt$ and $\kt$ by the same factor and divides $\at$ by this factor. Then $\lambda^2$, $\Gamma$ and $V_2$ all change by this same factor, so the exponent and $\Gamma/V_2$ do not change. Equation \eqref{eq:funcs} is one choice of this factor, and we use it throughout.

\section{Dependence on the rotation}
To see the pair-creation~\eqref{eq:beta} is actually due to the rotation, we change the rotation parameter $a$ and estimate the value. 
However, for the ultracold Kerr--de Sitter geometry, the rotation parameter is fixed in a special value.
On the other hand, the ultracold Kerr--Newman--de Sitter family allows us to change the rotation parameter. 
In the following, we briefly explain the scheme for finding the ultracold Kerr--Newman--de Sitter geometry. 
We start with the Kerr--Newman--de Sitter metric
\begin{equation}\label{eq:kn}
ds^2=\frac{\Delta_r}{\rho^2}\Bigl(d\hat t-\frac{a\sin^2\theta}{\Xi}\,d\hat\varphi\Bigr)^2-\frac{\rho^2}{\Delta_r}\,d\hat r^2-\frac{\rho^2}{\Delta_\theta}\,d\theta^2-\frac{\Delta_\theta\sin^2\theta}{\rho^2}\Bigl(a\,d\hat t-\frac{\hat r^2+a^2}{\Xi}\,d\hat\varphi\Bigr)^2 ,
\end{equation}
\begin{equation}\label{eq:Deltar}
\Delta_r=(\hat r^2+a^2)(1-\hat r^2)-2M\hat r+Q^2,\qquad \rho^2=\hat r^2+a^2\cos^2\theta .
\end{equation}
Here $M$ is the mass parameter, and $\Delta_\theta$ and $\Xi$ are the same as in Section 2.1. We write the coordinates $\hat t$, $\hat r$ and $\hat\varphi$ of \eqref{eq:kn} with hats, because $t$, $r$ and $\varphi$ are the near-horizon coordinates. The horizons are the zeros of $\Delta_r$, and in the ultracold case the three horizons merge at $\hat r=r_c$, so $\Delta_r$ has a triple root at $\hat r=r_c$. A triple root gives three conditions. Without the charge these conditions determine $M$, $a$ and $r_c$, and the conditions give \eqref{eq:params}. 
But with the charge they leave one free parameter, which we take to be $a$ \cite{Booth99},
\begin{equation}\label{eq:family}
r_c^2=\frac{1-a^2}{6},\qquad M=\frac23\,r_c\,(1-a^2),\qquad Q^2=3r_c^4-a^2,\qquad 0\le a\le2-\sqrt3 .
\end{equation}
The Kerr--de Sitter end of the family is $a=2-\sqrt3$, where the charge is zero and the parameters are those of \eqref{eq:params}. The non-rotating end is $a=0$, the ultracold Reissner--Nordstr\"om--de Sitter geometry \cite{Romans92,Mann95}.

Near the merged horizon every member of the family has a metric of the form \eqref{eq:metric}. This is the ultracold II limit of Booth and Mann \cite{Booth99}, which we write in the coordinates of Anninos and Hartman \cite{Anninos10},
\begin{equation}\label{eq:metricfam}
ds^2=\Gt(\theta)\,(dt^2-dr^2)-\Gt\at\,d\theta^2-\gamma\,\bigl(d\varphi+\kt(a)\,r\,dt\bigr)^2 .
\end{equation}
The functions $\Gt$, $\at$ and $\gamma$ are given by \eqref{eq:funcs} with $r_c$ from \eqref{eq:family}, and
\begin{equation}\label{eq:ktfam}
-\kt(a)=\frac{12\,a\,(1-a^4)}{(1+5a^2)^2} .
\end{equation}

For a neutral field, the equations of Sections 2-4 hold along the family for $a>0$, $\kt\neq0$. 
Note that for the derivation, only the form \eqref{eq:metric} of the metric is used, not the explicit $\kt$. 
In addition, a neutral field does not couple to the electromagnetic field, so the charge $Q$ has no effect to the Dirac equation. The rate at each $a$ is therefore \eqref{eq:Gamma} with $\kt(a)$ from \eqref{eq:ktfam} and the eigenvalues $\lambda_{n\eta}$ computed at that $a$.

At the non-rotating case $a=0$, the rate is zero. 
There is no frame-dragging at $a=0$, so $\kt=0$ and $\tilde K$ does not depend on $t$. There is then no crossing time, and $\Gamma=0$.

For the mode $|m_q|=\frac12$, $n=0$, the exponent increases as $a$ grows. Along the family, $-\kt$ in the scale of \eqref{eq:funcs} reaches its maximum $1.735$ at $a=0.255$ and then decreases slightly to $\sqrt3$. At the same time the lowest eigenvalue $\lambda_0(\frac12)$ decreases from $6^{1/4}=1.565$ at $a=0$ to $1.218$. The value at $a=0$ is exact, because for $a=0$ the functions $\Gt$ and $\at$ are both equal to the constant $r_c=6^{-1/2}$ and the eigenvalues are $\lambda_n=(|m_q|+n+\frac12)/\sqrt{r_c}$. The exponent thus goes monotonically from $-64$ at $a=0.02$ to $-5.4$ at the Kerr--de Sitter end (Table~\ref{tab:family}).

\begin{figure}[htbp]
\centering
\includegraphics[width=0.5\textwidth]{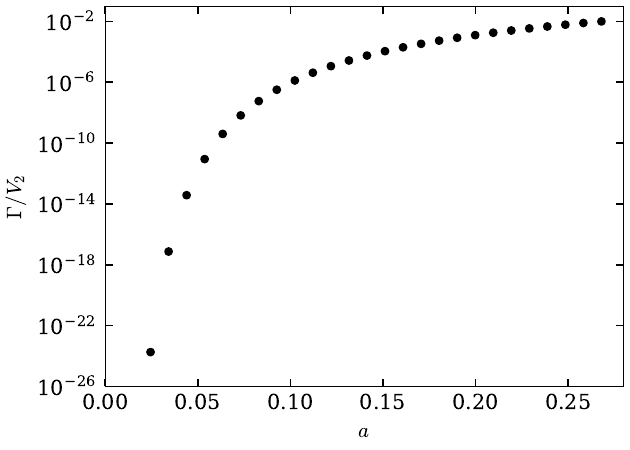}
\caption{The rate per unit four-volume, $\Gamma/V_2$, for a massless field along the ultracold Kerr--Newman--de Sitter family, with $\ell_{\rm dS}=1$. The points are the values on the grid of Section 5, computed with the modes $|m_q|\le\frac92$ and $n\le2$. The two leftmost points of the grid, $a=0.005$ and $a=0.0147$, where $\Gamma/V_2$ is $8.8\times10^{-114}$ and $1.0\times10^{-39}$, lie below the range shown. The right end, $a=2-\sqrt3$, is the Kerr--de Sitter black hole.}
\label{fig:family}
\end{figure}

For a massless field, we find numerically that the rate increases monotonically as the rotation parameter $a$ grows. 
On a grid of $28$ equally spaced values of $a$ from $0.005$ to $2-\sqrt3$ the rate increases at every step. 
At each $a$, we compute $\lambda_n$ for $|m_q|\le\frac92$ and $n\le2$ and summed the terms of \eqref{eq:Gamma} for these modes. The modes left out change $\Gamma$ by less than $1\%$ at every $a$ of the grid. Every computed $\lambda_n$ decreases as $a$ grows, and every computed term of \eqref{eq:Gamma} increases, also for $a>0.255$, where $-\kt$ decreases. The two quantities that do not depend on the scale of $t$ and $r$ (Section 4.4) are monotonic as well: the exponent of every computed term and the ratio $\Gamma/V_2$ both increase. Figure~\ref{fig:family} shows $\Gamma/V_2$ on this grid, and Table~\ref{tab:family} lists it at seven values of $a$. This ratio is largest at the Kerr--de Sitter end. The rate is zero without rotation and increases as $a$ grows, so the pairs are created by the rotation.

\begin{table}[htbp]
\centering
\caption{Massless field on the ultracold Kerr--Newman--de Sitter family. The exponent is $-\pi\lambda_0(\frac12)^2/(-\kt/2)$ for $|m_q|=\frac12$, $n=0$.}
\label{tab:family}
\begin{tabular}{cccccc}
\toprule
$a$ & $Q$ & $-\kt$ & $\lambda_0(\frac12)$ & exponent & $\Gamma/V_2$\\
\midrule
0.02 & 0.288 & 0.2390 & 1.5624 & $-64.2$ & $1.2\times10^{-29}$\\
0.05 & 0.284 & 0.5853 & 1.5487 & $-25.7$ & $1.4\times10^{-12}$\\
0.10 & 0.268 & 1.0883 & 1.5019 & $-13.0$ & $9.6\times10^{-7}$\\
0.15 & 0.239 & 1.4536 & 1.4313 & $-8.86$ & $1.0\times10^{-4}$\\
0.20 & 0.192 & 1.6640 & 1.3453 & $-6.83$ & $1.3\times10^{-3}$\\
0.25 & 0.104 & 1.7347 & 1.2520 & $-5.68$ & $6.4\times10^{-3}$\\
$2-\sqrt3$ & 0 & $\sqrt3$ & 1.2179 & $-5.38$ & $1.0\times10^{-2}$\\
\bottomrule
\end{tabular}
\end{table}

\section{Summary and outlook}
We have shown that, for a neutral Dirac field on the near-horizon ultracold Kerr--de Sitter geometry, the frame-dragging acts on each mode as a uniform electric field acts on a charged particle. The radial part of the Dirac equation has the same form as Sauter's equation, with the azimuthal number $m_q$ as the charge, the angular eigenvalue $\lambda_n$ as the mass and the constant $-\kt$ of the frame-dragging as the electric field. A pair is created in each mode with the probability \eqref{eq:beta}, and the sum over the modes gives the rate \eqref{eq:Gamma}, in which only the angular eigenvalues are computed numerically. For a massless field the rate per unit four-volume, $\Gamma/V_2$, is $1.0\times10^{-2}$ with $\ell_{\rm dS}=1$, and numerically it increases monotonically with the rotation parameter $a$ along the ultracold Kerr--Newman--de Sitter family, from zero at the non-rotating end. The neutral field couples to no electric field, so the pairs are created by the rotation. The result is the rotating counterpart of the charged ultracold case \cite{Belgiorno09,Belgiorno10}.

The rate refers to the near-horizon region and to its in-vacuum. The near-horizon region is not yet matched to the exterior region, and such a matching is needed to relate the result to the emission found by Unruh and Page \cite{Unruh74,Page76}. The result is also not yet extended to near-ultracold geometries, which have a small Hawking temperature, and it does not include the backreaction of the created pairs on the geometry.

\begin{center}
{\bf Acknowledgment}
\end{center}
We would like to thank Professor Thomas Curtright for
his hospitality and many kind considerations of Miami2026. 

\begin{multicols}{2}

\end{multicols}
\end{document}